\documentclass{SciPost}

\hypersetup{
    colorlinks,
    linkcolor={red!50!black},
    citecolor={blue!50!black},
    urlcolor={blue!80!black}
}

\usepackage[bitstream-charter]{mathdesign}
\DeclareSymbolFont{usualmathcal}{OMS}{cmsy}{m}{n}
\DeclareSymbolFontAlphabet{\mathcal}{usualmathcal}

\fancypagestyle{SPstyle}{
\fancyhf{}
\lhead{\colorbox{scipostblue}{\bf \color{white} ~SciPost Physics Proceedings }}
\rhead{{\bf \color{scipostdeepblue} ~Submission }}

\fancyfoot[C]{\textbf{\thepage}}
}
\usepackage{amsthm,mathtools}
\usepackage{tikz}

\newtheorem{theorem}{Theorem}
\newtheorem{proposition}[theorem]{Proposition}
\newtheorem{corollary}[theorem]{Corollary}
\theoremstyle{remark}
\newtheorem{remark}[theorem]{Remark}
\numberwithin{equation}{section}

\newcommand{\su}{\mathfrak{su}(1,1)}
\newcommand{\g}{\mathfrak g}
\newcommand{\Jac}{\mathfrak J_2}
\newcommand{\Jone}{\mathfrak J_1}
\newcommand{\Rac}{\mathfrak R_1}
\newcommand{\Xt}{X^{(123)}}
\newcommand{\cZ}{\mathcal Z}
\newcommand{\C}{\mathbb C}
\newcommand{\N}{\mathbb N}
\newcommand{\ket}[1]{|#1\rangle}

\newcommand{\hyp}[5]{{}_{#1}F_{#2}\!\left(\genfrac{}{}{0pt}{}{#3}{#4};#5\right)}

\begin{document}

\pagestyle{SPstyle}

\begin{center}{\Large \textbf{\color{scipostdeepblue}{
From the symmetry to the dynamical algebra of the generic\\ superintegrable model on the two-sphere\\
}}}\end{center}

\begin{center}\textbf{
Nicolas Cramp\'e\textsuperscript{1},
Quentin Labriet\textsuperscript{2},
Lucia Morey\textsuperscript{2},\\
Satoshi Tsujimoto\textsuperscript{3},
Luc Vinet\textsuperscript{2$\star$} and
Alexei Zhedanov\textsuperscript{4}
}\end{center}

\begin{center}
{\bf 1} Laboratoire d'Annecy de Physique Th\'eorique, Annecy, France
\\
{\bf 2} Centre de Recherches Math\'ematiques, Universit\'e de Montr\'eal, Montr\'eal, Canada
\\
{\bf 3} Graduate School of Informatics, Kyoto University, Kyoto, Japan
\\
{\bf 4} Leonhard Euler International Mathematical Institute, Saint Petersburg, Russia
\\[\baselineskip]
$\star$ \href{mailto:luc.vinet@umontreal.ca}{\small luc.vinet@umontreal.ca}
\end{center}

\definecolor{palegray}{gray}{0.95}
\begin{center}
\colorbox{palegray}{
  \begin{tabular}{ll}
 \hspace{-11pt} \begin{minipage}{0.18\textwidth}
    \includegraphics[width=28mm]{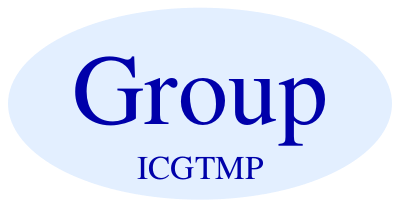}
  \end{minipage}
  &
  \begin{minipage}{0.75\textwidth}
    \begin{center}
    {\it 36th International Colloquium on Group Theoretical Methods in Physics}\\
    {\it Valladolid, 13-17 July 2026} \\
    \doi{10.21468/SciPostPhysProc.?}\\
    \end{center}
  \end{minipage}
\end{tabular}
}
\end{center}

\section*{\color{scipostdeepblue}{Abstract}}
\textbf{\boldmath{%
The generic superintegrable model on the two-sphere has the rank one Racah algebra as symmetry algebra and the
rank two Jacobi algebra $\Jac$ as dynamical algebra. We review how both arise from three copies of $\su$ and how
$\Jac$ yields the wavefunctions, given by two-variable Jacobi polynomials. We then show that $\Jac$, understood as the
algebra realized by the operators of the model, is the image of the centralizer in $U(\su)^{\otimes3}$ of the parabolic element that defines the sphere,
and we give relations for $\Jac$ in which the three coordinates play the role of Cartan generators and which are
covariant under permutations of the three factors.
}}

\vspace{\baselineskip}

\noindent\textcolor{white!90!black}{%
\fbox{\parbox{0.975\linewidth}{%
\textcolor{white!40!black}{\begin{tabular}{lr}%
  \begin{minipage}{0.6\textwidth}%
    {\small Copyright attribution to authors. \newline
    This work is a submission to SciPost Phys. Proc. \newline
    License information to appear upon publication. \newline
    Publication information to appear upon publication.}
  \end{minipage} & \begin{minipage}{0.4\textwidth}
    {\small Received Date \newline Accepted Date \newline Published Date}%
  \end{minipage}
\end{tabular}}
}}
}


\vspace{10pt}
\noindent\rule{\textwidth}{1pt}
\tableofcontents
\noindent\rule{\textwidth}{1pt}
\vspace{10pt}


\section{Introduction}

Superintegrable models are a good place to look for algebraic structures. Their constants of motion
do not all commute, they generate an algebra that explains the degeneracies of the spectrum, and this
algebra is frequently not a Lie algebra \cite{MPW}. The symmetry algebra acts within the
eigenspaces of the Hamiltonian. To relate states of different energies one needs a larger algebra, called dynamical
or spectrum-generating, for which the span of all the eigenstates is a single irreducible
module \cite{BNB}. For the bound states of the hydrogen atom, the two algebras are
$\mathfrak{so}(4)\subset\mathfrak{so}(4,2)$.

This contribution is about the corresponding pair for the generic superintegrable model on the
two-sphere, from which the other second-order superintegrable models in two dimensions
follow by limits and specializations \cite{KMP13}. Its symmetry algebra has long been known to be
the Racah algebra of rank one, $\Rac$ \cite{KMP07,GVZ14}. Its dynamical algebra was
identified recently \cite{Dyn}: it is the rank two Jacobi algebra $\Jac$, first introduced
in \cite{J2} from the bispectral properties of the two-variable Jacobi polynomials. The
representation theory of $\Jac$ solves the model, and the subalgebras of $\Jac$, arranged in
a pentagon, explain the structure of the wavefunctions \cite{Pent}.

The talk on which this text is based presented these results. We review them
here in a form that puts the emphasis on the algebra, and we add an answer to a natural question. The algebra $\Rac$ has an
intrinsic definition: up to the values of central elements, it is generated by the elements of $U(\su)^{\otimes3}$ that commute
with the diagonal action of $\su$ \cite{CGPV}. Is there a similar definition of $\Jac$? We show in Section~\ref{sec:cent} that $\Jac$, in the realization provided by the model, comes from the centralizer of a single element of the diagonal $\su$, the \emph{parabolic}
element whose value fixes the radius of the sphere (Theorem~\ref{thm:cent}). In physical terms,
$\Jac$ consists of all the observables built from the three copies of $\su$ that are compatible
with the constraint $x_1^2+x_2^2+x_3^2=1$.

This point of view leads in Section~\ref{sec:cartan} to a set of relations for $\Jac$ of Cartan type,
in which the three coordinates $X_1,X_2,X_3$ form the abelian subalgebra with respect to which
the other generators are organized. The relations treat the three factors on the same footing and
are short enough to be used by hand. Since the coordinates are parabolic, their adjoint action is
nilpotent, and strings of length three take the place of root vectors. Section~\ref{sec:solution} explains how the model is
solved with the help of $\Jac$, and Section~\ref{sec:conc} concludes.

\section{The model and its algebras}\label{sec:model}

\subsection{Three copies of \texorpdfstring{$\su$}{su(1,1)}}

The model is defined by the Hamiltonian
\begin{equation}\label{eq:H}
 \mathcal H=\hat{\mathcal J}_1^2+\hat{\mathcal J}_2^2+\hat{\mathcal J}_3^2
 +\frac{a^2-\frac14}{x_1^2}+\frac{b^2-\frac14}{x_2^2}+\frac{c^2-\frac14}{x_3^2},
 \qquad x_1^2+x_2^2+x_3^2=1,
\end{equation}
where $\hat{\mathcal J}_k=-i\epsilon_{klm}x_l\partial_m$, on the octant $x_1,x_2,x_3>0$ and with
$a,b,c>-1$. Its algebraic treatment \cite{GVZ14} starts from the relations
\begin{equation}\label{eq:su}
 [J_0,J_\pm]=\pm J_\pm,\qquad [J_+,J_-]=-2J_0,\qquad C=J_0^2-J_0-J_+J_-
\end{equation}
of $\su$ and its Casimir element. For our purposes a parabolic basis is more convenient. Let
\begin{equation}\label{eq:parab}
 X=2J_0+J_++J_-,\qquad T=2J_0-J_+-J_-,\qquad D=J_--J_+ .
\end{equation}
Then
\begin{equation}\label{eq:parabrel}
 [D,X]=2X,\qquad [D,T]=-2T,\qquad [T,X]=-4D,\qquad C=\tfrac18\{T,X\}+\tfrac14D^2,
\end{equation}
with $\{A,B\}=AB+BA$. In the realization of $\su$ as the dynamical algebra of the singular oscillator in one variable $x_i$,
\begin{equation}\label{eq:osc}
 X_i=x_i^2,\qquad D_i=x_i\partial_i+\tfrac12,\qquad
 T_i=-\partial_i^2+\frac{4\nu_i(\nu_i-1)+\frac34}{x_i^2},
\end{equation}
and the Casimir element takes the value $\nu_i(\nu_i-1)$. This is a representation of the positive discrete
series with lowest weight $\nu_i>0$ when functions behave as $x_i^{2\nu_i-1/2}$ at the origin. We take
\begin{equation}\label{eq:nu}
 \alpha_i=2\nu_i,\qquad (\alpha_1,\alpha_2,\alpha_3)=(a+1,b+1,c+1),\qquad
 c_i=\nu_i(\nu_i-1)=\tfrac14\alpha_i(\alpha_i-2).
\end{equation}

In the tensor product of three copies, a subscript or superscript indicates the factor, and
$Y^{(ij)}=Y^{(i)}+Y^{(j)}$, $Y^{(123)}=Y^{(1)}+Y^{(2)}+Y^{(3)}$ for $Y\in\su$. Denote by $C^{(ij)}$ and $C^{(123)}$ the
Casimir elements of these embeddings. Using \eqref{eq:osc} one finds that on the sphere
\begin{equation}\label{eq:HC}
 \mathcal H=4\,C^{(123)}+\tfrac34 ,\qquad \Xt=x_1^2+x_2^2+x_3^2=1 .
\end{equation}
The restriction to the sphere makes sense because $\Xt$ commutes with $C^{(123)}$. As the irreducible
components of the triple product have lowest weights $\nu_1+\nu_2+\nu_3+n$ with multiplicity $n+1$,
the energies are
\begin{equation}\label{eq:En}
 E_n=(2n+a+b+c+2)^2-\tfrac14,\qquad n\in\N ,
\end{equation}
and the level $E_n$ is $(n+1)$-fold degenerate.

\subsection{Symmetry and dynamical algebras}

The intermediate Casimir elements commute with $C^{(123)}$ and with $\Xt$. They are therefore constants
of motion. It is useful to normalize them as
\begin{equation}\label{eq:Ls}
\begin{gathered}
 L_1=-C^{(23)}+\tfrac14(b+c)(b+c+2),\qquad L_3=-C^{(12)}+\tfrac14(a+b)(a+b+2),\\
 L=-C^{(123)}+\tfrac14(a+b+c+1)(a+b+c+3),
\end{gathered}
\end{equation}
so that their eigenvalues are $-k(k+b+c+1)$, $-k(k+a+b+1)$ and $-n(n+a+b+c+2)$. The remaining one,
$L_2$, defined similarly from $C^{(13)}$, is not independent since
$L=L_1+L_2+L_3$. The elements $L_1$ and $L_3$ do not commute, and together with the central element $L$ they generate the
algebra $\Rac$.

To connect different energy levels, one adjoins two of the coordinates $X_i=X^{(i)}$. The algebra generated by
\begin{equation}\label{eq:five}
 L,\quad L_1,\quad L_3,\quad X_1,\quad X_3
\end{equation}
is the rank two Jacobi algebra $\Jac$ \cite{J2,Dyn}. The commuting pairs among these generators are
\begin{equation}\label{eq:five-comm}
 [L,L_1]=[L_1,X_1]=[X_1,X_3]=[X_3,L_3]=[L_3,L]=0 ,
\end{equation}
and all double commutators are at most quadratic in the generators; for instance
\begin{equation}\label{eq:exrel}
\begin{aligned}
 [[L,X_1],X_1]&=2X_1(1-X_1),\qquad [[L,X_1],X_3]=-2X_1X_3,\\
 [[L,X_1],L]&=2\{X_1,L\}-2L+2L_1-(a+b+c+1)\bigl((a+b+c+3)X_1-(a+1)\bigr).
\end{aligned}
\end{equation}
The complete list is found in \cite[Appendix~A]{Dyn}. We now describe the algebra in another way.

\section{The dynamical algebra as a centralizer}\label{sec:cent}

In this section and the next, $\Jac$ denotes the algebra generated by the five operators \eqref{eq:five} in the realization
\eqref{eq:osc} restricted to the sphere. It is a concrete algebra of operators, to be distinguished from the abstract algebra
defined by generators and relations in \cite{J2} and \cite[Appendix~A]{Dyn}. The operators satisfy these relations, but we do not
examine here whether they satisfy others that do not follow from them.

Let $\g=\su\otimes\C\simeq\mathfrak{sl}_2$ and let
\begin{equation}\label{eq:Zdef}
 \cZ=\{\,Y\in U(\g)^{\otimes3}:\ [\Xt,Y]=0\,\}
\end{equation}
be the centralizer of the diagonal parabolic element. The generators \eqref{eq:five} belong to $\cZ$, as do
the individual Casimir elements $C^{(i)}$. Is there anything else?

\begin{theorem}\label{thm:cent}
The algebra $\cZ$ is generated by the coordinates $X_1,X_2,X_3$, the Casimir elements $C^{(1)},C^{(2)},C^{(3)}$ and
the intermediate Casimir elements $C^{(12)},C^{(23)},C^{(13)}$. Over the central subalgebra
$\C[C^{(1)},C^{(2)},C^{(3)},\Xt]$ it is generated by the five elements
\[
 C^{(123)},\quad C^{(23)},\quad C^{(12)},\quad X_1,\quad X_3 .
\]
\end{theorem}

\begin{proof}
Use the filtration of $U(\g)^{\otimes3}$ by the degree in the generators of $\g$. The associated graded algebra is the
symmetric algebra $S(\g^{3})$, and symmetrization is an isomorphism of $\g$-modules from $S(\g^3)$ to
$U(\g)^{\otimes 3}$ for the diagonal adjoint action. The symbols of the elements of $\cZ$ are therefore exactly the
polynomials on $\g^3$ (identified with its dual by means of the Killing form) that are invariant under the one-parameter
unipotent subgroup $\mathcal U$ of $SL_2$ generated by $\Xt$.

These invariants are classical. Since $SL_2/\mathcal U\simeq\C^2\setminus\{0\}$, one has \cite{Grosshans}
\begin{equation}\label{eq:transfer}
 \C[\g^3]^{\,\mathcal U}\simeq\bigl(\C[\g^3]\otimes\C[\C^2]\bigr)^{SL_2}.
\end{equation}
In other words, they are the covariants of three binary quadratic forms, the $X_i$ corresponding to the leading coefficients of
the forms. As $-1\in SL_2$ acts trivially on $\g$, only polynomials of even degree on $\C^2$ contribute, and these form the
coordinate ring of the cone of vectors $u\in\g$ with $(u,u)=0$. Because $SL_2$ is reductive, every invariant in
\eqref{eq:transfer} is the restriction to that cone of an invariant of four vectors $u,v_1,v_2,v_3$ of $\g\simeq\C^3$ under $SO_3$. By the first fundamental theorem of
invariant theory \cite{Weyl}, those are generated by the scalar products and the $3\times3$ determinants. As
$(u,u)=0$, we are left with
\begin{equation}\label{eq:FFT}
 (u,v_i),\qquad (v_i,v_j),\qquad \det(u,v_i,v_j),\qquad \det(v_1,v_2,v_3).
\end{equation}
Up to non-zero factors and, for $i\neq j$ in the second set, up to the addition of $C^{(i)}$ and $C^{(j)}$, the first two sets are the symbols of $X_i$ and of $C^{(i)}$, $C^{(ij)}$. The last two are the symbols of
the commutators
\begin{equation}\label{eq:VKdef}
 [C^{(ij)},X_i]=X_iD_j-X_jD_i,\qquad
 [C^{(12)},C^{(23)}]=-\tfrac14\sum_{i,j,k}\epsilon_{ijk}X_iD_jT_k ,
\end{equation}
obtained from \eqref{eq:parabrel}. Given $Y\in\cZ$, its symbol is thus a polynomial in the symbols of elements of the algebra generated by
the $X_i$, $C^{(i)}$ and $C^{(ij)}$. Subtracting the corresponding element of that algebra lowers the degree of $Y$, and the first
statement follows by induction. The second one results from $X_2=\Xt-X_1-X_3$ and
$C^{(13)}=C^{(123)}-C^{(12)}-C^{(23)}+C^{(1)}+C^{(2)}+C^{(3)}$.
\end{proof}

\begin{remark}\label{rem:d}
The argument applies to any number $d$ of factors: the centralizer of the diagonal parabolic element in $U(\g)^{\otimes d}$ is
generated by the $X_i$, the $C^{(i)}$ and the $C^{(ij)}$, $1\le i<j\le d$.
\end{remark}

\begin{corollary}\label{cor:J2}
The dynamical algebra $\Jac$ of the model \eqref{eq:H} is the image of the centralizer $\cZ$ in the realization \eqref{eq:osc} restricted to the sphere, where
\begin{equation}\label{eq:spec}
 C^{(i)}=\nu_i(\nu_i-1),\quad i=1,2,3,\qquad \Xt=1 .
\end{equation}
\end{corollary}

The corollary has a simple meaning in the
language of constrained systems \cite{Dirac}. The model on the sphere is obtained from three singular oscillators by
imposing $\Xt=1$ on the states. The operators that commute with the constraint act on the constrained states, and $\cZ$ contains all
of them that can be formed from the $\su$ generators. The theorem says that the
Hamiltonian, two constants of motion and two coordinates suffice to produce every one.

The symmetry algebra fits in the same picture. The centralizer of the whole diagonal $\su$ in $U(\g)^{\otimes3}$
is generated by the Casimir elements $C^{(i)}$ and $C^{(ij)}$ \cite{CGPV}. One therefore has
\begin{equation}\label{eq:chain}
 \text{centralizer of }\su\ \text{(symmetry)}\quad\subset\quad
 \text{centralizer of }\Xt\ \text{(dynamical)} .
\end{equation}
Requiring commutation with a single element of the diagonal $\su$, instead of all of it, turns the
symmetry algebra into the dynamical algebra. For the use of commutants in the construction of superintegrable systems, see also \cite{CLMZ}.

\section{Relations of Cartan type}\label{sec:cartan}

\subsection{The generators and their brackets}

The proof of Theorem~\ref{thm:cent} singles out natural generators. For $i\neq j$ let
\begin{equation}\label{eq:BV}
\begin{gathered}
 B_{ij}=B_{ji}=C^{(ij)}-C^{(i)}-C^{(j)}=\tfrac14(T_iX_j+X_iT_j)+\tfrac12D_iD_j,\\
 V_{ij}=-V_{ji}=[B_{ij},X_i]=X_iD_j-X_jD_i,\qquad
 K=[B_{12},B_{23}]=[B_{23},B_{31}]=[B_{31},B_{12}] .
\end{gathered}
\end{equation}
The equality of the three expressions for $K$ holds because $B_{12}+B_{23}+B_{31}$ commutes with each
$B_{ij}$. We write $c_i$ for the central elements $C^{(i)}$.

\begin{proposition}\label{prop:cartan}
Let $i,j,k$ be distinct. In $\cZ$ the following relations hold:
\begin{align}
 &[X_i,X_j]=0,\qquad [B_{ij},X_i]=V_{ij},\qquad [B_{ij},X_k]=0,\label{eq:c1}\\
 &[V_{ij},X_i]=-2X_iX_j,\qquad [V_{ij},X_j]=2X_iX_j,\qquad [V_{ij},X_k]=0,\label{eq:c2}\\
 &[V_{ij},V_{jk}]=2X_jV_{ik},\label{eq:c3}\\
 &[V_{ij},B_{ij}]=\{B_{ij},X_j-X_i\}+4c_iX_j-4c_jX_i,\label{eq:c4}\\
 &[V_{ik},B_{ij}]=2X_jB_{ik}-2X_iB_{jk},\label{eq:c5}
\intertext{and, for $(i,j,k)$ a cyclic permutation of $(1,2,3)$,}
 &[K,X_i]=2X_jB_{ik}-2X_kB_{ij},\label{eq:c6}\\
 &[K,B_{ij}]=\{B_{ij},B_{ik}-B_{jk}\}+4c_jB_{ik}-4c_iB_{jk}.\label{eq:c7}
\end{align}
The generators moreover satisfy
\begin{align}
 &X_iV_{jk}+X_jV_{ki}+X_kV_{ij}=0,\label{eq:s1}\\
 &V_{ij}^2=-2\{X_iX_j,B_{ij}\}+4c_iX_j^2+4c_jX_i^2+4X_iX_j,\label{eq:s2}\\
 &X_iK=-V_{ij}B_{ik}-V_{ki}B_{ij}-2c_iV_{jk}-2X_jB_{ik}+2X_kB_{ij},\label{eq:s3}
\end{align}
the last one for $(i,j,k)$ cyclic.
\end{proposition}

\begin{proof}
The relations \eqref{eq:c1} and \eqref{eq:c2} follow at once from \eqref{eq:parabrel}, and \eqref{eq:s1} from the expression of
$V_{ij}$. For \eqref{eq:c3}, the commutator $[X_iD_j-X_jD_i,\,X_jD_k-X_kD_j]$ receives the contributions
$2X_iX_jD_k$ and $-2X_jX_kD_i$ of the first with the first and of the second with the second terms. The other two vanish.
Relations \eqref{eq:c4} and \eqref{eq:c5} are obtained in the same way with the help of $[D,T]=-2T$ and $[T,X]=-4D$; in \eqref{eq:c4} the
products $D_i^2$ and $\{T_i,X_i\}$ combine into $c_i$. Next, \eqref{eq:c6} is \eqref{eq:c5} and the Jacobi identity: for $i=1$,
$[K,X_1]=[[B_{12},X_1],B_{23}]=[V_{12},B_{23}]=-[V_{21},B_{23}]$. Relations \eqref{eq:c7}, \eqref{eq:s2} and \eqref{eq:s3} are identities in
$U(\g)^{\otimes3}$ that are checked by putting both sides in normal order.
\end{proof}

All the relations have been verified by computer algebra in the realization \eqref{eq:osc} with $\nu_1,\nu_2,\nu_3$ kept arbitrary,
which is faithful on $U(\g)^{\otimes3}$. The commutators of $K$ with the $V_{ij}$ follow from the others by the Jacobi identity. We do not address
here the question of whether the list is a complete set of defining relations.

In \eqref{eq:c1}--\eqref{eq:s3} nothing distinguishes one of the three factors, whereas the choice \eqref{eq:five} of five generators breaks the
permutation symmetry. The usual generators are recovered from
\begin{equation}\label{eq:dico}
 L_1=-B_{23}+\tfrac12\alpha_2\alpha_3,\qquad L_3=-B_{12}+\tfrac12\alpha_1\alpha_2,\qquad
 L=-\sum_{i<j}B_{ij}+\tfrac12\sum_{i<j}\alpha_i\alpha_j ,
\end{equation}
and the relations of \cite[Appendix~A]{Dyn} from those of Proposition~\ref{prop:cartan} with $X_1+X_2+X_3=1$. For example, $[L,X_1]=-V_{12}-V_{13}$, and
\eqref{eq:c2} gives $[[L,X_1],X_1]=2X_1(X_2+X_3)=2X_1(1-X_1)$ and $[[L,X_1],X_3]=-2X_1X_3$, as in \eqref{eq:exrel}. The linear
relation $[L_1,X_3]-[L,X_3]=[L,X_1]-[L_3,X_1]$, which appears in \cite{Dyn} as a consequence of the others, only says
that $V_{13}+V_{31}=0$.

\subsection{Strings instead of roots}

In what sense are these relations of Cartan type? The coordinates $X_1,X_2,X_3$ generate an abelian subalgebra, and the other
generators are organized by its adjoint action. For a semisimple Lie algebra, this action is diagonalizable and
yields the root vectors. Here the $X_i$ are parabolic and act nilpotently:
by \eqref{eq:c1} and \eqref{eq:c2}, $(\operatorname{ad}X_i)^3$ annihilates every $B_{ij}$, and each pair of indices gives a string
\begin{equation}\label{eq:string}
 B_{ij}\ \xrightarrow{\ \operatorname{ad}X\ }\ V_{ij}\ \xrightarrow{\ \operatorname{ad}X\ }\ X_iX_j\ \xrightarrow{\ \operatorname{ad}X\ }\ 0 .
\end{equation}
These strings play the part of the root vectors. In a realization where the coordinates act by multiplication, they reflect the order of the differential
operators: $B_{ij}$ is of second order, $V_{ij}$ of first order and $X_iX_j$ of order zero. The elements $V_{ij}$ generate infinitesimal
displacements parallel to the edges of the triangle $X_1+X_2+X_3=1$. According to \eqref{eq:c3} they close among themselves, as the
$\mathfrak{gl}_3$ root vectors $E_{ij}$ and $E_{jk}$ do, except that the structure constants are replaced by functions of the
coordinates; and \eqref{eq:s1} says that the three displacements are not independent.

\subsection{The realization on the triangle}

The Cartan-type relations lead directly to the differential operators of the model. In a representation where the $X_i$ are
multiplications by variables $q_i$ with $q_1+q_2+q_3=1$, \eqref{eq:c2} says that $V_{ij}$ is a first-order operator.
Conjugating by a function, one can take
\begin{equation}\label{eq:Vreal}
 V_{ij}=-2q_iq_j\,\partial_{ij}+\alpha_jq_i-\alpha_iq_j,\qquad \partial_{ij}=\partial_{q_i}-\partial_{q_j},
\end{equation}
which is compatible with \eqref{eq:c3} and \eqref{eq:s1}. Relation \eqref{eq:s2}, rewritten with \eqref{eq:c1} as
\begin{equation}\label{eq:Bsolve}
 4X_iX_jB_{ij}=-V_{ij}^2+2(X_i-X_j)V_{ij}+4c_iX_j^2+4c_jX_i^2 ,
\end{equation}
then determines $B_{ij}$. The result is $B_{ij}=-\mathcal L_{ij}+\frac12\alpha_i\alpha_j$ with
\begin{equation}\label{eq:Lij}
 \mathcal L_{ij}=q_iq_j\,\partial_{ij}^2+(\alpha_iq_j-\alpha_jq_i)\,\partial_{ij} .
\end{equation}
According to \eqref{eq:dico}, $L_1=\mathcal L_{23}$, $L_3=\mathcal L_{12}$ and $L=\mathcal L_{12}+\mathcal L_{23}+\mathcal L_{13}$. In the independent
variables $x=q_1$, $y=q_2$,
\begin{equation}\label{eq:Lxy}
\begin{aligned}
 L&=x(1-x)\partial_x^2+y(1-y)\partial_y^2-2xy\,\partial_x\partial_y\\
 &\quad+\bigl[a+1-(a+b+c+3)x\bigr]\partial_x+\bigl[b+1-(a+b+c+3)y\bigr]\partial_y .
\end{aligned}
\end{equation}
These are the operators of \cite{J2,Dyn}. They annihilate constants, and $L$ maps a polynomial of degree $n$ to
$-n(n+a+b+c+2)$ times itself plus terms of lower degree. This gives the spectrum \eqref{eq:En} once more.

\section{Algebraic solution of the model}\label{sec:solution}

\subsection{The physical representation}

The states of the model are labelled by the eigenvalues of $L$ and $L_1$:
\begin{equation}\label{eq:nk}
 L\ket{n,k}=-n(n+a+b+c+2)\ket{n,k},\qquad L_1\ket{n,k}=-k(k+b+c+1)\ket{n,k},\qquad 0\le k\le n .
\end{equation}
In \cite{Dyn} these vectors are constructed in the tensor product of three discrete series representations. One
first couples the factors with Clebsch--Gordan coefficients, that is, with Hahn polynomials. One then diagonalizes $\Xt$ in place of $J_0^{(123)}$, which
brings in Laguerre polynomials, and one retains the generalized eigenvectors for which $\Xt=1$. That this last step is
compatible with the action of $\Jac$ is precisely the statement that $\Jac$ centralizes $\Xt$.

The actions of the other generators are then found from the representation theory of $\su$ and contiguity relations. The coordinate $X_1$
commutes with $L_1$ and changes only $n$:
\begin{equation}\label{eq:X1act}
 X_1\ket{n,k}=\alpha^1_{nk}\ket{n+1,k}+\alpha^2_{nk}\ket{n,k}+\alpha^3_{nk}\ket{n-1,k},
\end{equation}
where, with $\sigma=a+b+c$ and in the normalization $\langle n,k|n,k\rangle=h_{n,k}$ of \eqref{eq:norm} below,
\begin{equation}\label{eq:alphas}
\begin{gathered}
 \alpha^1_{nk}=-\frac{(n-k+1)(n+k+\sigma+2)}{(2n+\sigma+2)(2n+\sigma+3)},\qquad
 \alpha^3_{nk}=-\frac{(n-k+a)(n+k+b+c+1)}{(2n+\sigma+1)(2n+\sigma+2)},\\
 \alpha^2_{nk}=\frac12\left(1-\frac{(2k+\sigma+1)(2k-a+b+c+1)}{(2n+\sigma+1)(2n+\sigma+3)}\right).
\end{gathered}
\end{equation}
The element $L_3$ commutes with $L$ and is tridiagonal in $k$, while $X_3$ changes $n$ and $k$ by at most one unit and has nine terms.
The coefficients are given in \cite{Dyn}. The coordinates connect all the levels, and the space of states is an irreducible
module of $\Jac$.

\subsection{The pentagon and the wavefunctions}

\begin{figure}[ht]
\centering
\begin{tikzpicture}[scale=1.0,every node/.style={font=\small}]
 \def\R{1.75}
 \foreach \n/\ang/\lab in {A/90/{X_1,\,X_3},B/162/{X_1,\,L_1},C/234/{L_1,\,L},D/306/{L,\,L_3},E/18/{L_3,\,X_3}}
  {\coordinate (\n) at (\ang:\R);\fill (\n) circle (2pt);}
 \draw[very thick] (A)--(B)--(C);
 \draw[thick] (C) (A)--(E)--(D);
 \draw[thick,dashed] (C)--(D);
 \node[above=2pt] at (A) {$\{X_1,X_3\}\ \ \ket{x,y}$};
 \node[left=3pt,align=right] at (B) {$\{X_1,L_1\}$\\ $\ket{x,k}$};
 \node[below left=1pt,align=right] at (C) {$\{L,L_1\}$\\ $\ket{n,k}$};
 \node[below right=1pt,align=left] at (D) {$\{L,L_3\}$\\ $\ket{n,\ell}^{\pi}$};
 \node[right=3pt,align=left] at (E) {$\{L_3,X_3\}$};
 \node at (126:0.95) {$\Jone$};\node at (198:0.95) {$\Jone$};\node at (270:1.0) {$\Rac$};
 \node at (342:0.95) {$\Jone$};\node at (54:0.95) {$\Jone$};
\end{tikzpicture}
\caption{The pentagon of $\Jac$. Generators at the same vertex commute. A solid edge stands for a rank one Jacobi
algebra and the dashed edge for the Racah algebra. The thick path leads from the position basis to the energy basis.}
\label{fig:pentagon}
\end{figure}
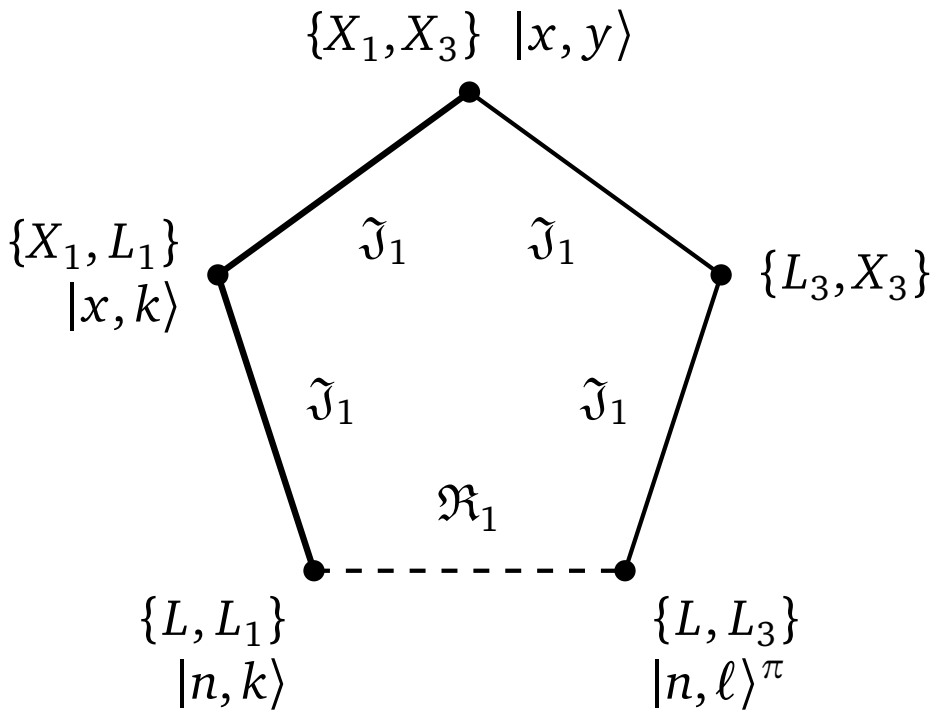

The five commuting pairs \eqref{eq:five-comm} form a cycle, which we represent by the pentagon of
Figure~\ref{fig:pentagon}. Each vertex carries a commuting pair and hence a basis of joint eigenvectors. Two
adjacent vertices share one generator. The other two generate, together with the shared one, a rank one algebra in which the shared generator is central.

The nature of each edge is read off from Section~\ref{sec:cartan}. Take the edge where $X_1$ is shared. The generators $L_1$ and $X_3$
involve only the factors $2$ and $3$, and \eqref{eq:c2} and \eqref{eq:c4} for this pair, with $X_2+X_3=1-X_1$, are the relations of the rank one Jacobi algebra $\Jone$ \cite{GLZ,GIVZ}
in the variable $X_2/(1-X_1)$, with parameters $(b,c)$. On the edge where $L_1$ is shared, the factors $2$ and $3$ behave as a single one.
Indeed, \eqref{eq:c2} and \eqref{eq:c4} only use the relations of the two copies of $\su$ involved, and one may take the first
copy and the diagonal embedding in the other two, of lowest weight $\nu_2+\nu_3+k$. The result is again $\Jone$, now in the
variable $X_1$ and with parameters $(a,\,b+c+2k+1)$. The two edges on the right are obtained by exchanging $1$ and $3$. The last edge, with $L$ shared, involves
\eqref{eq:c7} and is of Racah type.

The overlaps between the eigenbases of the two generators of $\Jone$ are Jacobi polynomials \cite{GLZ,GIVZ}, which we take on $[0,1]$:
\begin{equation}\label{eq:J1}
 J_n^{(\alpha,\beta)}(u)=\frac{(\alpha+1)_n}{n!}\,\hyp21{-n,\ n+\alpha+\beta+1}{\alpha+1}{u}.
\end{equation}
The wavefunctions are the overlaps between the position and the energy bases. Going from one to the other along the thick path amounts to
inserting a resolution of the identity in the basis $\ket{x,k}$. The first overlap contains $\delta(x-x')$ because $X_1$ is shared, and the second
contains $\delta_{kk'}$ because $L_1$ is. The sum and the integral disappear and there remains a product \cite{Pent}:
\begin{gather}
 \langle x,y\,|\,n,k\rangle=x^{\frac a2}\,y^{\frac b2}\,(1-x-y)^{\frac c2}\;J^{(a,b,c)}_{n,k}(x,y),\label{eq:wf}\\
 J^{(a,b,c)}_{n,k}(x,y)=J^{(a,\,b+c+2k+1)}_{n-k}(x)\,(1-x)^k\,J_k^{(b,c)}\!\Bigl(\frac{y}{1-x}\Bigr).\label{eq:J2}
\end{gather}
These are the two-variable Jacobi polynomials on the triangle \cite{Proriol,Koornwinder,DX}. The derivation accounts for their form: the parameter of the first factor depends on $k$ because that factor
comes from an edge where the last two copies of $\su$ have been coupled to weight $\nu_2+\nu_3+k$. The norms are
\begin{equation}\label{eq:norm}
 h_{n,k}=N^{(a,b+c+2k+1)}_{n-k}N^{(b,c)}_k,\qquad
 N_n^{(\alpha,\beta)}=\frac{\Gamma(n+\alpha+1)\Gamma(n+\beta+1)}{(2n+\alpha+\beta+1)\,n!\,\Gamma(n+\alpha+\beta+1)} ,
\end{equation}
for the measure $dx\,dy$ on the triangle. For the surface measure of the sphere, with $x=x_1^2$, $y=x_2^2$ and $1-x-y=x_3^2$, the wavefunctions acquire
the additional factor $(x_1x_2x_3)^{1/2}$.

In this approach the bispectral properties of the polynomials are the statement that they intertwine two realizations of $\Jac$. The
differential equations are \eqref{eq:nk} with the operators \eqref{eq:Lij}, and the recurrence relations are the actions of $X_1$ and $X_3$ on the vectors
$\ket{n,k}$; \eqref{eq:X1act} becomes, for instance,
\begin{equation}\label{eq:rec}
 x\,J_{n,k}^{(a,b,c)}=\alpha^1_{nk}J_{n+1,k}^{(a,b,c)}+\alpha^2_{nk}J_{n,k}^{(a,b,c)}+\alpha^3_{nk}J_{n-1,k}^{(a,b,c)} .
\end{equation}

\subsection{The other side of the pentagon}

The path on the right of the pentagon diagonalizes $L_3$ instead of $L_1$. By the symmetry that exchanges the first and
third factors, it leads to the polynomials $J^{(c,b,a)}_{n,\ell}(1-x-y,y)$. These correspond to separation of variables in the
spherical coordinates with polar axis $x_3$. The two families diagonalize the same Hamiltonian, and they are related across the dashed edge by the overlaps of the Racah algebra. Let
$\hat J^{(a,b,c)}_{n,k}=h_{n,k}^{-1/2}J^{(a,b,c)}_{n,k}$ and denote by $\hat J^{(c,b,a)}_{n,\ell}$ the polynomials normalized
similarly with $a$ and $c$ exchanged. Then
\begin{multline}\label{eq:dunkl}
 \hat J^{(c,b,a)}_{n,\ell}(1-x-y,\,y)=\\
 (-1)^n\sum_{m=0}^{n}\rho^{(n)}_{\ell m}\;
 \hyp43{-m,\ m+b+c+1,\ -\ell,\ \ell+a+b+1}{b+1,\ n+a+b+c+2,\ -n}{1}\;\hat J^{(a,b,c)}_{n,m}(x,y),
\end{multline}
where the factors $\rho^{(n)}_{\ell m}>0$ are the square roots of the products of weights and inverse norms that make the
Racah polynomials orthonormal.
This connection formula is due to Dunkl \cite{Dunkl}; the pentagon provides its interpretation \cite{Pent}. The simplest case,
$n=1$, $\ell=0$ and $a=b=c=0$, reads $1-3z=-\frac12(1-3x)-\frac32(1-x-2y)$ with $z=1-x-y$, and is a check of the signs. Composing the two paths around the pentagon yields an identity
between univariate Jacobi and Racah polynomials that is a continuous analogue of the Biedenharn--Elliott relation.

A cyclic permutation of the three factors produces two more pentagons and a third family of polynomials. In terms of the relations of
Proposition~\ref{prop:cartan} this symmetry of order three is manifest.

\section{Conclusion}\label{sec:conc}

The generic superintegrable model on the two-sphere is governed by two nested algebras. We have
seen that they answer the same question asked of two different subalgebras of the diagonal $\su$: the Racah algebra $\Rac$
commutes with all of it, and the Jacobi algebra $\Jac$ with the element $\Xt$ that defines the sphere. This explains why the five
operators found in \cite{Dyn} are sufficient. The Cartan-type relations display the
permutation symmetry of $\Jac$ and reduce the derivation of the differential realization to a few lines.

Several extensions suggest themselves. The first concerns the model on $S^{d-1}$, which involves $d$ copies of $\su$, the higher rank Racah
algebra \cite{DBGVV,Iliev} and Jacobi polynomials in $d-1$ variables. Remark~\ref{rem:d} is a starting point, and we plan to return to this case elsewhere. The second is the model with reflections, whose symmetry algebra is the
Bannai--Ito algebra \cite{GVZBI}. There $\su$ is replaced by the superalgebra $\mathfrak{osp}(1|2)$, and it is natural to ask if the centralizer
of the element that defines the sphere is again the dynamical algebra. Finally, the model has a discrete counterpart whose wavefunctions are Hahn polynomials in two variables \cite{IX}, and it would be of interest to examine its dynamical algebra from the same point of view.

\section*{Acknowledgements}
LV thanks the organizers of Group36 for the opportunity to present this work and for their hospitality in Valladolid.

\paragraph{Funding information}
NC is partially supported by the international research project AAPT of the CNRS. The research of ST is supported by JSPS KAKENHI (Grant Number
24K00528). LV is funded in part by a Discovery Grant from the Natural Sciences and Engineering Research Council (NSERC) of Canada. QL and LM
enjoy postdoctoral fellowships provided by this grant. AZ is supported by the Ministry of Science and Higher Education of the Russian Federation.




\end{document}